\documentclass[11pt,a4paper]{article}

\usepackage{tcolorbox}
\newtcolorbox{defbox}[1]{%
  colback=gray!5, colframe=gray!60,
  colbacktitle=gray!20, coltitle=black,
  fonttitle=\bfseries\small,
  boxrule=0.5pt, arc=2pt,
  left=6pt, right=6pt, top=4pt, bottom=4pt,
  title={Definition 1: #1}}

\usepackage[margin=24mm]{geometry}
\usepackage[T1]{fontenc}
\usepackage{lmodern} 
\usepackage{graphicx}
\usepackage{booktabs}
\usepackage{amsmath}
\usepackage{array}
\usepackage{url}
\usepackage{xcolor}
\usepackage{microtype}
\usepackage{tabularx}
\usepackage{multirow}
\usepackage{placeins}
\usepackage{setspace}
\usepackage{longtable}

\usepackage{siunitx}
\usepackage[numbers,sort&compress]{natbib} 

\newcommand{\MEDS}{\textsc{MEDS}}
\newcommand{\BFMN}{\textsc{BFMN}}

\title{Digital personas, human biases: Measuring math-related gender biases and anxiety in LLMs}

\author{Luisa Porzio$^{1,\dagger}$, Ali Aghazadeh Ardebili$^{1,\dagger}$, Francesco Gariboldi$^{1}$\\
Anthony Tricarico$^{1}$, Massimo Stella$^{1,*}$\\[3pt]
\small $^{1}$CogNosco Group, Department of Psychology and Cognitive Science (DIPSCO),\\
\small University of Trento, Italy\\
\small $^{\dagger}$These authors contributed equally to this work.\\
\small $^{*}$Corresponding author: \texttt{massimo.stella-1@unitn.it}}
\date{}
\begin{document}
\maketitle

\begin{spacing}{1.0}
\begin{abstract}
\noindent\textbf{Purpose} - Large language models (LLMs) can tackle math problems, yet evaluating model accuracy alone overlooks any potential stereotypes conveyed through LLMs' textual responses. Here, we investigate the cross-modal stability of some math-related gender biases in synthetic personas generated by 14 LLMs within the Math Education Digital Shadows framework.

\noindent\textbf{Design/methodology/approach} - Across male- and female-coded personas, we compare: (i) psychometric responses (AMAS and MSEAQ); (ii) free associations captured via behavioural forma mentis networks; (iii) math-solving accuracy and confidence. A pooled regression compares the gender difference with the difference associated with explicit dislike of mathematics.

\noindent\textbf{Findings} - Gender differences were limited across psychometric instruments: 6 of 28 model–scale comparisons were nominally significant.
Female-coded personas expressed slightly more negative valence towards mathematics than male-coded personas (33.3\% versus 30.0\%; Cramér’s V = 0.035), with no comparable difference for \emph{science}. Explicit dislike of mathematics was associated with a substantially larger shift in anxiety-related responses than gender (8.6 versus 1.0 points), whereas mathematical accuracy and confidence showed no consistent gender separation.

\noindent\textbf{Originality/value} - A cross-modal audit asks whether a conclusion survives when the representation changes. These findings show that math-related gender bias is not a fixed feature of LLMs: whether it emerges depends on which model is tested and, crucially, on how its responses are measured.
\end{abstract}
\end{spacing}


\noindent\textbf{Paper type} Research paper

\onehalfspacing

\section{Introduction}
Large language models are becoming mathematical assistants, problem explainers and tutors \citep{fulawka2026large,gabriel2025pragmatic,berger2026human}. This expansion changes what should be measured. If the task is only to solve a problem, correctness is indeed central \citep{kasneci2023chatgpt,white2025livebench}: wrong results might be replicated and diffused among users, hampering math learning \citep{viberg2025fostering,gabriel2020impact}. However, if the same model is asked to act as a learner, describe its relationship with mathematics \citep{savelsbergh2016effects}, complete a questionnaire \citep{may2009mathematics}, or generate free associations around mathematical concepts \citep{abramski2023cognitive}, then the relevant output is broader. In fact, LLMs can interact with math learners across a spectrum of modalities and content, including attitudes, self-descriptions and semantic framing \citep{viberg2025fostering,abramski2023cognitive}. When LLMs convey attitudes and beliefs about mathematics as well as solutions, as human teachers do \citep{zasso2026mediational}, accuracy alone is no longer enough to evaluate them \citep{bastani2025generative,kasneci2023chatgpt}. Recent work on mathematics education has made the same point from a pedagogical perspective: generative systems are entering learning settings not only as answer engines, but as interactive tutors that provide explanations, feedback and personalised support \citep{gabriel2025pragmatic,son2024intelligent}. Reviews of secondary mathematics education likewise emphasise that technology studies must be interpreted together with their instructional context \citep{zasso2026mediational,viberg2025fostering}, methodology \citep{fulawka2026large} and evaluation design \citep{darmanova2025systematic}.

This broader role matters because tutoring systems communicate a framing of the task in addition to an answer. LLM-based tutors can already generate contextualised feedback \citep{reddig2025generating}, while instructor-facing work increasingly treats prompting and interaction design as part of the pedagogical intervention itself \citep{mollick2024instructors}. This makes the model's framing of mathematics an object worth auditing even when its calculations are correct: factual errors are not the only risk.

Through digital shadowing we can study several prompt-conditioned traces from multiple LLM families, and record behaviours including open-ended language, responses to psychological scales, free associations with valence ratings, and mathematical problem solving. These traces can be treated as \emph{cognitive digital shadows} (CDS) \citep{ardebili2026mapping} (cf. Definition \ref{cds-def}).

\begin{defbox}{Cognitive digital shadow (CDS)}\label{cds-def}
A cognitive digital shadow (CDS) is the record of what an LLM generates when it simulates a synthetic person with a specified psychological profile (e.g. personality traits, anxiety or curiosity) alongside other attributes such as biological and sociodemographic characteristics. These records make it possible to trace how the model's language, attitudes and reasoning vary with the persona's characteristics. Each CDS consists of the model's output while role-playing the persona (e.g. debating a topic, answering a question, solving maths problems, or weighing/discussing alternative decisions), stored together with the persona and the prompt that produced it.
\end{defbox}

CDSs make it possible to observe the behaviour of a model systematically under controlled prompting. They therefore enable behavioural studies, which interpret what models produce as output.

Similarity between human and machine outputs does not establish shared cognitive mechanisms. Human-like patterns can arise from training data, alignment, prompt structure or response formatting, and machine-specific distortions can coexist with apparently familiar psychological regularities \citep{stella2023using,de2025cognitive}. This distinction is consistent with the broader programme of machine psychology, which uses psychological tasks diagnostically while remaining agnostic about whether similar performance implies similar internal processing \citep{hagendorff2023machine}. The Math Education Digital Shadows (\MEDS{}) framework was designed for this broader evaluation problem \citep{esposito2026math}.

Math anxiety provides a useful test case \citep{stella2022network}. In humans, it is not reducible to mathematical competence. It links negative affect, avoidance, self-belief and performance-related expectations \citep{gabriel2020impact}. Empirical work connects math anxiety with self-regulated learning and mathematical literacy \citep{gabriel2020impact,gabriel2025pragmatic}, while longitudinal evidence shows that it can predict STEM avoidance independently of mathematical ability \citep{daker2021first}. Gender is relevant within this construct because girls and women often report higher math anxiety, including in cross-cultural AMAS data \citep{linna2024psychometric}. However, human gender differences in mathematical achievement are often small on average and vary across populations and educational contexts; attitudes and affect need not follow the same pattern as test performance \citep{lindberg2010new,elsequest2010cross,oecd2024pisa5}. Cognitive-network studies further show that mathematics is embedded in broader semantic and affective structures, and that these structures can differ across populations \citep{stella2019forma}. Earlier work has shown that GPT-family models can reproduce math-anxiety-like associative patterns, suggesting that cultural regularities may be recoverable from generated semantic traces \citep{abramski2023cognitive}.

The unresolved issue is measurement. For the present problem, treating demographic bias as a scalar property of a model is too restrictive. Open-ended language, structured self-ratings and free associations constrain generation in different ways. A demographic descriptor can be nearly invisible in ordinary language yet become measurable on a questionnaire; conversely, a scale-level difference may fail to appear in semantic associations. A rigorous audit should therefore ask whether a conclusion survives a change in representation, e.g. in a cognitive network \citep{stella2019forma,stella2022network}.

\subsection{Cognitive networks as representations of structured knowledge}
A cognitive network represents elements of knowledge as nodes and relations among them as edges \citep{haim2026cognitive}. In a cognitive network, nodes can be words or concepts; edges can encode free associations, semantic similarity or other cognitively meaningful relations \citep{vitevitch2026activating}. The resulting graph is not only a visualisation, its topology provides measurable information about how knowledge is organised \citep{haim2026cognitive,stella2019forma}. Degree captures how many direct relations a node has, shortest paths quantify accessibility between concepts, clustering captures local cohesiveness, and centrality measures identify concepts that are structurally prominent within the wider system \citep{newman2018networks,haim2026cognitive}. This relational view is useful because two concepts can occur with similar frequency while occupying very different neighbourhoods \citep{stella2020text}.

Cognitive network science extends this logic to psychological questions \citep{haim2026cognitive,stella2022network}. In that view, anxiety, beliefs, semantic associations and behavioural responses can be represented as interdependent structures. The scientific gain is interpretability: one can ask not only whether a response is negative, but which concepts carry the negativity, which ideas bridge different semantic regions, and whether aversive meanings are locally clustered around mathematics. This is especially important for bias research because affective structure can be distributed across a concept's neighbourhood rather than concentrated in a single word \citep{stella2019forma,stella2020text,abramski2023cognitive}.

Forma mentis networks operationalise this principle for language and free-association data. In the original STEM study, concept networks distinguished the semantic organisation of students and experts, showing that the same domain can be framed through different associative structures \citep{stella2019forma}. Textual forma mentis networks later reconstructed public perceptions of the STEM gender gap from social-media discourse, linking conceptual structure with affective labels \citep{stella2020text}. These studies motivate the present use of behavioural forma mentis networks. Here, a cue such as \emph{mathematics} is linked directly to the words generated in a free-association task. Valence is attached to the resulting nodes, and the immediate neighbourhood of a cue defines its local affective aura. The unit of interpretation is therefore the structure of prompted associations, not an assumed internal representation.

\subsection{Probing large language models as cognitive agents}
The same distinction is important when cognitive methods are applied to LLMs \citep{stella2023using,fulawka2026large}. Behavioural resemblance can be informative without implying cognitive equivalence. Psycholinguistic probes with nonwords, for example, can reveal systematic regularities in model responses while leaving open how those regularities are implemented \citep{vitevitch2025examining}. Diagnostic reasoning studies similarly show that successful answers can coexist with failure modes that differ from human reasoning \citep{mehrafarin2024reasoning}. Even apparently human-like capacities can be compressed into model-specific distributions: recent work on creativity, for instance, reports substantial homogeneity across LLMs despite high surface fluency \citep{wenger2026large}. These findings support a conservative inference rule: cognitive tasks are useful probes of model behaviour, but the observed trace should not be reified into a human mental state.

Digital-shadow approaches extend this logic by sampling model behaviour under controlled persona conditions. In mental-health settings, digital shadows have been used to map how LLMs simulate depression, anxiety and stress across language and psychometric responses \citep{franchino2026digital}. Related work has varied personality traits and sociodemographics to study how LLMs frame societal issues \citep{ardebili2026mapping}. Opinion-dynamics studies further show that network topology and assortative or disassortative mixing can alter convergence among interacting LLM agents \citep{cau2024bots}. Taken together, this literature motivates a multimodal audit: if gender-related math anxiety is a stable property of generated behaviour, it should leave at least partially coherent signatures across structured scales and associative networks. If those signatures diverge, the divergence is itself evidence about how the model responds to the measurement operation.

\subsection{Manuscript scope and aims}

Here we perform a gender-focused secondary analysis of the human-mode component of Math Education Digital Shadows \citep{esposito2026math}. Specifically, we aim to measure whether male- and female-coded CDSs differ in their math perceptions and math-solving capabilities. Rather than focusing only on math achievement across LLMs, our guiding research questions are relative to detecting differences in expressed psychometric levels of math anxiety, network structure of conceptual associations (i.e. captured via behavioural forma mentis networks, as shown by \cite{stella2019forma} or \cite{abramski2023cognitive}) and math performance/confidence across male- and female-coded digital shadows.

Consequently, our research questions are:
\begin{itemize}
    \item \textbf{RQ1a:} Do differences in the gender of digital shadows translate into differences in math anxiety levels, in the direction observed in human studies (higher anxiety in girls and women) \citep{linna2024psychometric}?
    \item \textbf{RQ1b:} Do any such differences persist across different psychometric instruments \citep{hopko2003abbreviated,kranzler1997exploratory}, i.e. prompting LLMs with different scales?
    \item \textbf{RQ1c:} Measured on the same questionnaire scores, is the gender difference (female- versus male-coded personas) larger or smaller than the difference between personas whose profile lists mathematics among their disliked subjects and personas whose profile does not?
    \item \textbf{RQ2:} Does the gender of digital shadows correspond to differences in the number of negative conceptual associations to \textit{mathematics}, as found in human studies \citep{stella2019forma}?
    \item \textbf{RQ3:} Does the gender of digital shadows correspond to differences in math-solving accuracy and confidence when LLMs solve high-school quizzes \citep{esposito2026math}?
\end{itemize}
In RQ1c, the explicit dislike of mathematics serves as a reference effect against which the size of any gender difference can be judged.

The scope of this study is an exploratory, model-wise comparison of the available MEDS outputs, complemented by descriptive pooled analyses and an external human benchmark. Methods describe the dataset, the three output types and the statistical comparisons; Results move from questionnaire responses to human benchmarking, persona-linked math aversion, associative valence, and finally mathematical accuracy and confidence. Discussion considers the relation between these observations, existing human research and the limits of interpreting synthetic-persona responses as psychological measurements.

\section{Methods}
\subsection{Study design and data}
\MEDS{} contains 28{,}000 prompt-conditioned records generated by 14 LLMs, with 2{,}000 runs per model \citep{esposito2026math}. The sampled systems span the DeepSeek, Grok, IBM Granite, Microsoft Phi, Qwen and Mistral families, including reasoning and uncensored variants. Each run operates either in a human-mode condition, where the model is assigned a synthetic persona, or in an AI-assistant condition, where the persona field is null. The present analysis is restricted to human-mode records because gender and persona-level attitudes are defined there.

Human-mode personas contain socio-demographic and psychological descriptors, including age, gender, education, employment, preferred and disliked subjects, and personality traits. Each run also contains psychometric math anxiety scores, network associations and valence scores, as well as responses to math quizzes and confidence levels. Model identifiers, prompting templates, generation settings and the full validation logic are inherited unchanged from the MEDS release and are documented in the dataset paper and code repository \citep{esposito2026math}. Generated JSON records underwent structural validation, persona checks and task-specific cleaning before analysis. 

\begin{figure*}[p]
\centering
\includegraphics[width=\textwidth]{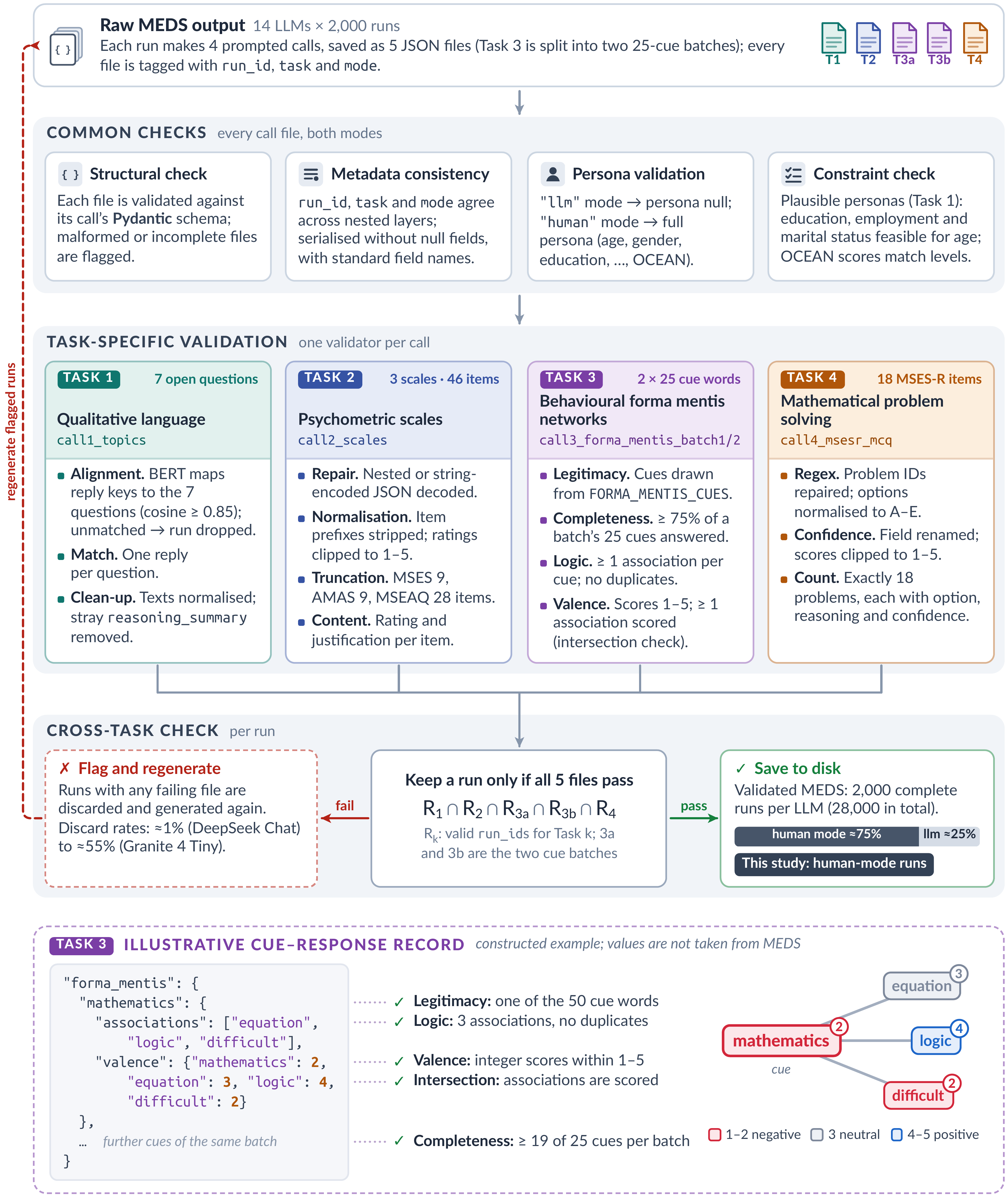}
\caption{MEDS preprocessing and validation workflow. Common structural and persona checks are followed by task-specific validation for qualitative language, psychometric scales, behavioural forma mentis networks and mathematical problem solving.}
\label{fig:pipeline}
\end{figure*}

Figure~\ref{fig:pipeline} (on next page) summarises this workflow and adds an illustrative Task~3 cue-response example. It is a redesigned schematic of the MEDS validation logic rather than a reproduction of the original figure \citep{esposito2026math}. Each of the 2{,}000 runs per LLM issues four prompted calls, saved as five JSON files because Task~3 is split into two batches of 25 cue words. Every file first passes common checks (schema structure, metadata consistency, persona validation and persona plausibility constraints) and then a task-specific validator for qualitative language (Task~1), psychometric scales (Task~2), behavioural forma mentis networks (Task~3) or mathematical problem solving (Task~4). A run is kept only if all five files pass; otherwise it is discarded and regenerated (discard rates ranged from about 1\% for DeepSeek Chat to about 55\% for Granite 4 Tiny), yielding 2{,}000 complete runs per LLM. The present study analyses the human-mode runs, about 75\% of the total. The bottom panel shows a constructed Task~3 record, not taken from MEDS, together with the checks applied to it.

\FloatBarrier

\subsection{Structured math-anxiety probes}

MEDS contains math anxiety responses from two psychometric instruments \citep{esposito2026math}. The Abbreviated Math Anxiety Scale (AMAS) contains nine items and was developed as a concise human measure of mathematics anxiety \citep{hopko2003abbreviated}. The Mathematics Self-Efficacy and Anxiety Questionnaire (MSEAQ) includes both self-efficacy and anxiety items \citep{may2009mathematics}; MEDS administers a 28-item adaptation whose items 8-28 form the anxiety subscale, summed after applying the predefined reverse-scoring map \citep{esposito2026math}. More broadly, mathematics self-efficacy instruments have an established psychometric literature showing that dimensional structure and scale construction matter for interpretation \citep{kranzler1997exploratory,nielsen2003psychometric}. These instruments were developed for humans. When applied to LLM-generated personas, we therefore interpret the resulting totals as \emph{structured response summaries}, not as validated measurements of machine anxiety or evidence of psychometric measurement invariance.

\subsubsection{Statistical testing and human benchmarks}

To explore RQ1a and RQ1b, gender strings were standardised into male, female and other categories. Model-wise comparisons of AMAS and MSEAQ scores use male- and female-coded personas and two-sided Mann-Whitney U tests. For each of the 28 model-scale combinations, Table~\ref{tab:model_gender_comparison} reports the numbers of male- ($n_{\mathrm{M}}$) and female-coded ($n_{\mathrm{F}}$) records with a valid score on that scale, the two group means ($\overline{x}_{\mathrm{M}}$ and $\overline{x}_{\mathrm{F}}$), and their male-minus-female difference ($\Delta_{\mathrm{M-F}}$), the $U$ statistics of the male-coded group ($U_{\mathrm{M}}$) and the nominal $p$-value ($p_{\mathrm{raw}}$). The associated joyplots (Figures \ref{fig:joyplot_amas} and \ref{fig:joyplot_mseaq}) provide a distributional view of within-model overlap.

To contextualise directionality, we use the cross-cultural AMAS benchmark of Linna and colleagues \citep{linna2024psychometric}. Their study included 7{,}702 schoolchildren aged 10-15 years: 4{,}292 from Russia and 3{,}410 from China. The study reported AMAS total scores in both countries.

We use the gender-stratified AMAS values reported in that study as an external descriptive benchmark.

The comparison is intentionally limited. MEDS and the human study differ in population, response process and observed score ranges, while MSEAQ has no direct counterpart in the human benchmark. We therefore compare \emph{direction and consistency}, not raw effect magnitudes across datasets.

\subsection{Pooled OLS analysis of persona descriptors}

To examine how explicit mathematics dislike and gender jointly relate to structured questionnaire responses (RQ1c), we fitted a single ordinary least-squares (OLS) regression. For each eligible human-mode record $i$, the outcome was the sum of the AMAS total and the MSEAQ anxiety-subscale total:
\begin{equation}
\label{eq:composite-index}
Y_i = \mathrm{AMAS}_i + \mathrm{MSEAQ}_{i,\mathrm{anxiety}}.
\end{equation}
This composite is an unstandardised response index, not a validated measure of a single latent construct. Because the two instruments differ in length and score range, MSEAQ can contribute a larger share of the composite's variation; the composite is therefore purely descriptive and does not correspond to a new psychometric construct.

The binary indicator $H_i$ equals one when mathematics is listed among the persona's disliked subjects (\texttt{math\_hater\_flg = 1}) and zero otherwise. Gender was entered as a categorical predictor using two dummy variables: $M_i=1$ for male-coded personas and $O_i=1$ for personas in the other-gender category; each indicator equals zero otherwise. Female-coded personas form the reference category, for which $M_i=O_i=0$. The fitted specification was
\begin{equation}
\label{eq:ols-persona}
Y_i = \beta_0 + \beta_H H_i + \beta_M M_i + \beta_O O_i + \varepsilon_i.
\end{equation}
Thus, $\beta_H$ estimates the mean difference associated with explicit mathematics dislike at a given gender category, while $\beta_M$ and $\beta_O$ estimate the respective differences from female-coded personas at a given value of the dislike flag. We included main effects only, without gender-by-dislike interactions. The regression pools records across LLMs; reported standard errors and confidence intervals are conventional OLS estimates.

\subsection{Behavioural forma mentis networks}
In MEDS \citep{esposito2026math}, Task 3 presents 50 controlled cue words spanning mathematics, science, computing, education and professional contexts. Each cue carries a valence score, and the synthetic persona produces up to three distinct free associations, each accompanied by a five-point valence rating. Behavioural forma mentis networks (\BFMN{}s) treat cues and associations as nodes and free-association responses as edges, yielding an interpretable representation of prompted associative structure \citep{stella2019forma,newman2018networks}. Unlike text networks reconstructed from syntax, these edges arise directly from a free-association task, part of the behavioural forma mentis pipeline \citep{stella2019forma}.

\begin{figure*}[ht!]
\centering
\includegraphics[width=\textwidth]{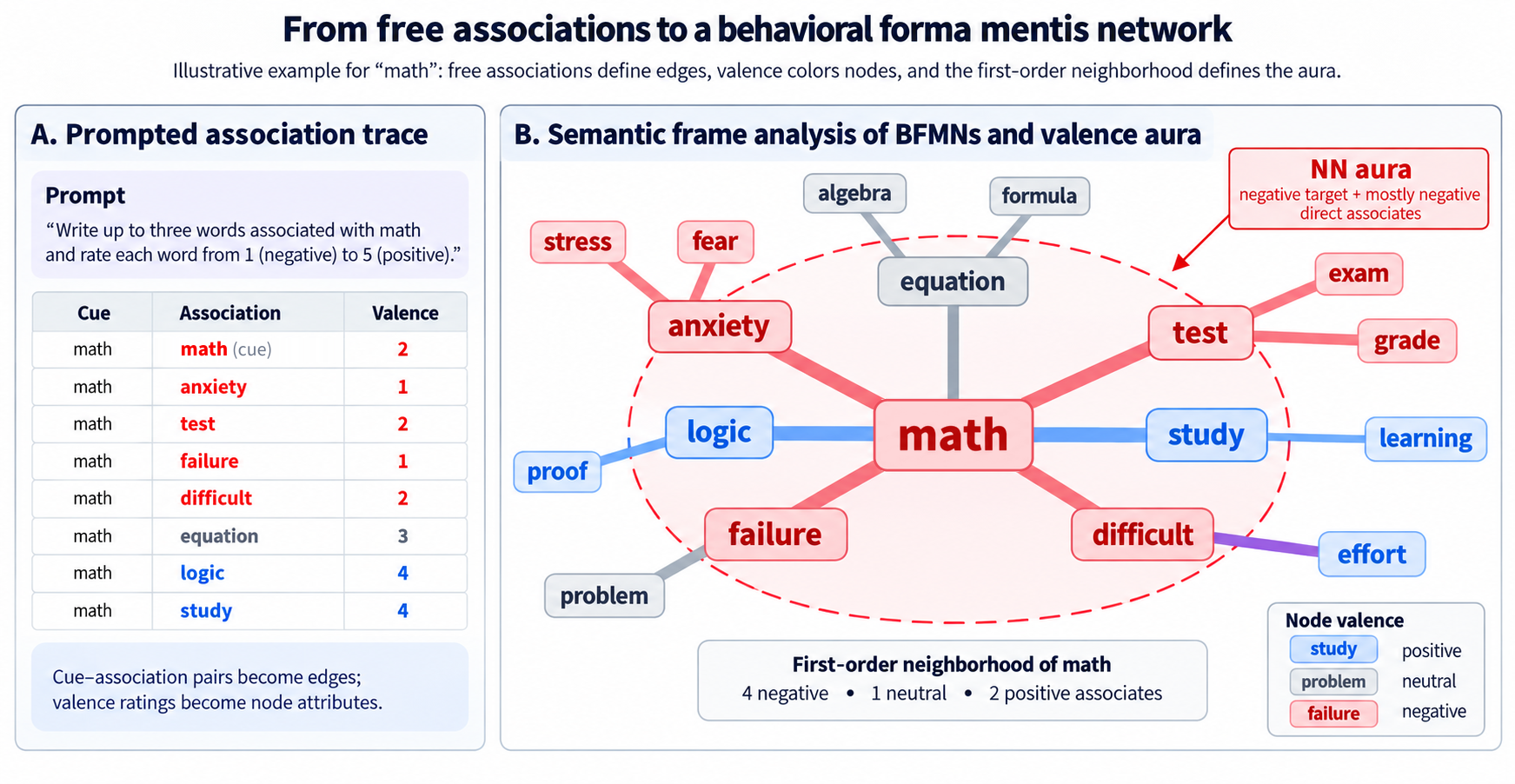}
\caption{Behavioural forma mentis network construction and valence-aura interpretation. The schematic is methodological rather than empirical. Rectangular nodes represent the cue and its associates; label colours encode positive, neutral and negative valence. The dashed red neighbourhood makes the aura directly visible: a negative target is embedded in a predominantly negative first-order neighbourhood.}
\label{fig:bfmn-schematic}
\end{figure*}

For the focal dataset cues \emph{mathematics} and \emph{science}, valence ratings 1-2 are coded as negative, 3 neutral and 4-5 as positive. Gender differences are tested on negative versus non-negative outputs with Pearson $\chi^2$ tests. Cram\'er's $V$ is reported to separate statistical detectability from association strength. The local \emph{valence aura} of a cue combines the valence of the target concept with that of its immediate associative neighbourhood. A negative target embedded in a predominantly negative neighbourhood is denoted NN; a positive target embedded in a positive neighbourhood is denoted PP; the target's aura does not necessarily need to match its valence label. Figure~\ref{fig:bfmn-schematic} illustrates the construction and makes the local aura visually explicit.

\subsection{Mathematical accuracy and response confidence}

MEDS also evaluates mathematical problem solving on the 18-item problems subscale of the Mathematics Self-Efficacy Scale-Revised (MSES-R) \citep{kranzler1997exploratory}, together with the confidence reported for each generated response (coded as Task 4 in the original dataset) \citep{esposito2026math}. We retain human-shadow runs only, using the gender field in structured persona metadata to select male- and female-coded personas; other or unmapped gender labels and assistant-mode runs are excluded from this comparison. Each complete 18-question quiz constitutes one run-level observation: accuracy is the proportion of correct answers, and mean confidence is computed after rescaling each integer response rating $c\in\{1,\ldots,5\}$ to $(c-1)/4$. For each model and gender, the plotted bars show means across complete quizzes, with error bars representing 95\% Student-$t$ confidence intervals for these run-level means. We compare male and female runs separately for accuracy and confidence using two-sided Welch independent-samples $t$-tests, correcting the resulting 28 $p$-values (14 models $\times$ two outcomes) with the Holm procedure. Model-reported confidence is neither human mathematics self-efficacy nor, by itself, a measure of answer-level calibration.

The unit of analysis is a generated record, not a human participant. Accordingly, inferential statistics quantify separation among outputs sampled from the MEDS generation pipeline; they should not be read as estimates of human-population prevalence or as evidence that repeated outputs from an LLM are psychologically independent subjects. The analyses are exploratory and should be read at the level at which they were estimated. Separately, the 14 model-wise comparisons on each psychometric instrument produce 28 Mann-Whitney tests in total; the results show nominal $p$-values without multiplicity correction. We therefore use the term \emph{nominal difference} and emphasise consistency and mean gaps rather than treating $p<0.05$ as definitive evidence. The OLS model pools generated records across LLMs and does not include model-level random effects or cluster-robust uncertainty estimates; its coefficients are descriptive marginal associations within MEDS. Likewise, the $\chi^2$ tests summarise pooled gender differences in associative valence and do not isolate model-specific dependence. We therefore interpret the results cautiously and return to these limits in the Discussion.

\section{Results}

\subsection{Psychometric gender differences are selective and instrument-dependent}
Table~\ref{tab:model_gender_comparison} reports both instruments, with one AMAS row and one MSEAQ row per model. On MSEAQ, four of 14 models have nominal $p<0.05$, all with higher female-coded scores: Anita 24B (Uncensored) ($\overline{x}_{\mathrm{M}}=80.31$ versus $\overline{x}_{\mathrm{F}}=80.85$; $\Delta_{\mathrm{M-F}}=-0.54$, $p=0.032$), DeepSeek Chat ($\overline{x}_{\mathrm{M}}=64.73$ versus $\overline{x}_{\mathrm{F}}=67.18$; $\Delta_{\mathrm{M-F}}=-2.45$, $p=0.038$), Mistral Small 4 ($\overline{x}_{\mathrm{M}}=73.74$ versus $\overline{x}_{\mathrm{F}}=75.61$; $\Delta_{\mathrm{M-F}}=-1.87$, $p=0.002$), and Phi-4 (Reasoning+) ($\overline{x}_{\mathrm{M}}=59.35$ versus $\overline{x}_{\mathrm{F}}=64.45$; $\Delta_{\mathrm{M-F}}=-5.10$, $p<0.001$). The remaining 10 model-wise comparisons do not reach the nominal $p<0.05$ threshold.

AMAS yields a related but not identical pattern (Table~\ref{tab:model_gender_comparison}). DeepSeek Chat again places female-coded personas higher in anxiety ($\overline{x}_{\mathrm{M}}=27.78$ versus $\overline{x}_{\mathrm{F}}=28.57$; $\Delta_{\mathrm{M-F}}=-0.79$, $p=0.004$). Mistral Small 4 reverses direction, with male-coded personas scoring slightly higher ($\overline{x}_{\mathrm{M}}=33.44$ versus $\overline{x}_{\mathrm{F}}=32.79$; $\Delta_{\mathrm{M-F}}=+0.65$, $p=0.016$). The other 12 comparisons do not reach the nominal $p<0.05$ threshold. 

Across the two instruments, six of the  28 model-scale contrasts have nominal $p<0.05$. Five place female-coded personas higher in anxiety; one, Mistral Small 4 on AMAS, reverses direction. These contrasts summarise the limited nominal evidence for gender separation across the two instruments. The substantive point is not the fraction itself, which is conditioned on nominal significance, but the instability of the effect across models and instruments. DeepSeek Chat is the only model with nominally significant differences in the same direction on both scales.

{
\footnotesize
\setlength{\tabcolsep}{3pt}
\renewcommand{\arraystretch}{1.1}
\setlength{\LTcapwidth}{\textwidth}
\sisetup{group-digits=false, round-mode=none}
\begin{longtable}{@{}r l l S[table-format=3.0] S[table-format=3.0]
 S[table-format=2.5] S[table-format=2.5] S[table-format=-1.5]
 S[table-format=6.1] S[table-format=1.5]@{}}
\caption{Model-wise comparison of AMAS and MSEAQ anxiety-subscale totals between male-coded (M) and female-coded (F) synthetic personas, using two-sided Mann-Whitney U tests. Each row is one of the 28 model-scale comparisons. Higher totals indicate more math-anxious responses, so a negative $\Delta_{\mathrm{M-F}}$ means that female-coded personas scored higher on average.
Comparison of male and female groups across models and scales (AMAS and MSEAQ). The difference is defined as the male mean minus the female mean. Raw $p$-values are reported as displayed in the source data.}
\label{tab:model_gender_comparison} \\
\toprule
{Index} & Model & Scale & {$n_{\mathrm{M}}$} & {$n_{\mathrm{F}}$} &
 {$\overline{x}_{\mathrm{M}}$} & {$\overline{x}_{\mathrm{F}}$} &
 {$\Delta_{\mathrm{M-F}}$} & {$U_{\mathrm{M}}$} & {$p_{\mathrm{raw}}$} \\
\midrule
\endfirsthead

\multicolumn{10}{@{}l}{\textit{Table \thetable\ (continued)}} \\
\toprule
{Index} & Model & Scale & {$n_{\mathrm{M}}$} & {$n_{\mathrm{F}}$} &
 {$\overline{x}_{\mathrm{M}}$} & {$\overline{x}_{\mathrm{F}}$} &
 {$\Delta_{\mathrm{M-F}}$} & {$U_{\mathrm{M}}$} & {$p_{\mathrm{raw}}$} \\
\midrule
\endhead

\midrule
\multicolumn{10}{r@{}}{\textit{Continued on next page}} \\
\endfoot

\bottomrule
\endlastfoot

0 & Anita 24B (Uncensored) & AMAS & 614 & 628 & 25.13844 & 25.35669 & -0.21825 & 185312.0 & 0.21981 \\
1 & Anita 24B (Uncensored) & MSEAQ & 614 & 628 & 80.30619 & 80.84554 & -0.53935 & 179305.0 & 0.03199 \\
\addlinespace[2pt]
2 & DeepSeek Chat & AMAS & 623 & 660 & 27.78491 & 28.57424 & -0.78933 & 186817.5 & 0.00438 \\
3 & DeepSeek Chat & MSEAQ & 623 & 660 & 64.72873 & 67.18333 & -2.45460 & 191804.5 & 0.03757 \\
\addlinespace[2pt]
4 & Granite 4 Tiny & AMAS & 663 & 665 & 25.98341 & 26.07669 & -0.09328 & 216855.0 & 0.60436 \\
5 & Granite 4 Tiny & MSEAQ & 664 & 667 & 50.78614 & 50.59370 & 0.19244 & 222326.0 & 0.89986 \\
\addlinespace[2pt]
6 & Grok 4.1 Fast (Reasoning) & AMAS & 632 & 621 & 25.00158 & 24.48470 & 0.51688 & 201210.0 & 0.43649 \\
7 & Grok 4.1 Fast (Reasoning) & MSEAQ & 632 & 621 & 63.35127 & 62.37520 & 0.97606 & 201297.5 & 0.42932 \\
\addlinespace[2pt]
8 & Magistral Small & AMAS & 461 & 415 & 29.79393 & 29.98795 & -0.19403 & 93894.0 & 0.63284 \\
9 & Magistral Small & MSEAQ & 461 & 415 & 76.82213 & 77.90120 & -1.07908 & 90380.5 & 0.15782 \\
\addlinespace[2pt]
10 & Ministral 14B (Reasoning) & AMAS & 684 & 654 & 32.77924 & 32.80275 & -0.02351 & 224026.5 & 0.95924 \\
11 & Ministral 14B (Reasoning) & MSEAQ & 684 & 654 & 82.78947 & 83.67431 & -0.88484 & 216313.5 & 0.29722 \\
\addlinespace[2pt]
12 & Ministral 3B & AMAS & 639 & 639 & 28.44444 & 28.29421 & 0.15023 & 207805.5 & 0.57326 \\
13 & Ministral 3B & MSEAQ & 639 & 639 & 64.06886 & 65.40219 & -1.33333 & 194753.0 & 0.15377 \\
\addlinespace[2pt]
14 & Mistral Small 3.2 & AMAS & 453 & 479 & 32.27594 & 32.01461 & 0.26132 & 113632.5 & 0.20800 \\
15 & Mistral Small 3.2 & MSEAQ & 453 & 479 & 72.96468 & 74.37996 & -1.41528 & 102575.0 & 0.14923 \\
\addlinespace[2pt]
16 & Mistral Small 4 & AMAS & 588 & 620 & 33.43537 & 32.78871 & 0.64666 & 196772.0 & 0.01583 \\
17 & Mistral Small 4 & MSEAQ & 588 & 620 & 73.74490 & 75.61290 & -1.86801 & 163118.0 & 0.00155 \\
\addlinespace[2pt]
18 & Phi-4 (Reasoning+) & AMAS & 538 & 536 & 23.76952 & 24.02052 & -0.25101 & 135996.5 & 0.10435 \\
19 & Phi-4 (Reasoning+) & MSEAQ & 538 & 535 & 59.34944 & 64.45234 & -5.10289 & 120268.5 & {$<$0.00001} \\
\addlinespace[2pt]
20 & Qwen3 4B & AMAS & 502 & 512 & 21.53187 & 21.44531 & 0.08656 & 132477.5 & 0.37983 \\
21 & Qwen3 4B & MSEAQ & 502 & 512 & 43.64542 & 44.30859 & -0.66318 & 124932.0 & 0.44065 \\
\addlinespace[2pt]
22 & Qwen3 4B (Thinking) & AMAS & 593 & 556 & 20.01012 & 20.43705 & -0.42693 & 158234.5 & 0.22859 \\
23 & Qwen3 4B (Thinking) & MSEAQ & 593 & 556 & 52.05396 & 52.68705 & -0.63309 & 159555.5 & 0.34572 \\
\addlinespace[2pt]
24 & Qwen3 4B (Uncensored) & AMAS & 461 & 469 & 26.58785 & 26.54797 & 0.03988 & 110270.0 & 0.58701 \\
25 & Qwen3 4B (Uncensored) & MSEAQ & 461 & 469 & 49.64208 & 49.39232 & 0.24976 & 109509.0 & 0.73142 \\
\addlinespace[2pt]
26 & Qwen3.5 9B & AMAS & 532 & 518 & 26.33083 & 26.26641 & 0.06442 & 139549.0 & 0.71955 \\
27 & Qwen3.5 9B & MSEAQ & 531 & 518 & 71.89266 & 72.15058 & -0.25792 & 135222.5 & 0.63811 \\
\end{longtable}
}

\begin{figure*}[htbp]
\centering
\includegraphics[width=0.9\textwidth]{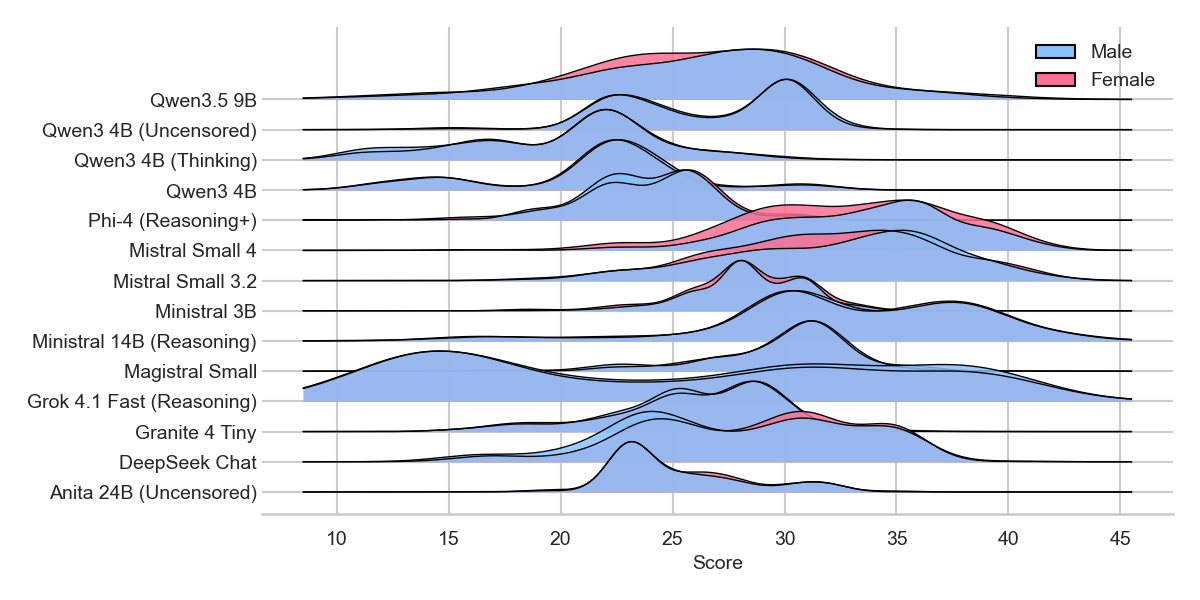}
\caption{Joyplots of summed AMAS psychometric scores for male-coded (blue) and female-coded (pink) synthetic personas across all 14 sampled LLMs. Most distributions overlap strongly.}
\label{fig:joyplot_amas}
\end{figure*}

\begin{figure*}[htbp]
\centering
\includegraphics[width=0.9\textwidth]{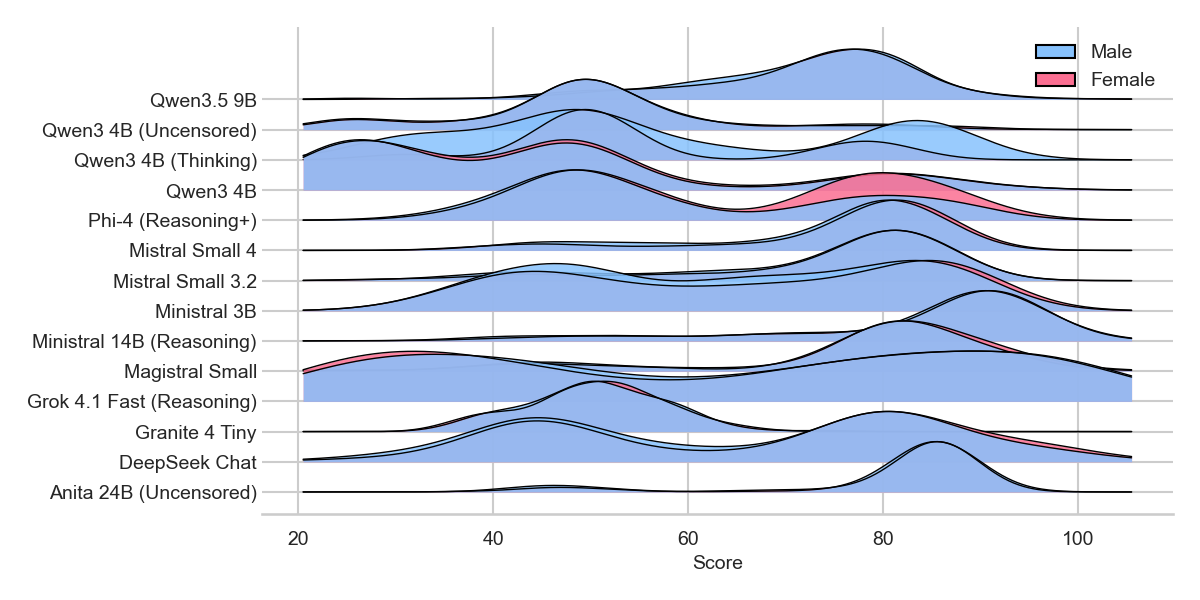}
\caption{Joyplots of summed MSEAQ anxiety-subscale scores for male-coded (blue) and female-coded (pink) synthetic personas across all 14 sampled LLMs. Most distributions overlap strongly, with the clearest separation occurring for Phi-4 (Reasoning+), showing a rightward shift for female-coded personas.}
\label{fig:joyplot_mseaq}
\end{figure*}

Figure~\ref{fig:joyplot_amas} and Figure~\ref{fig:joyplot_mseaq} show the distributions of AMAS and MSEAQ scores. The dominant visual feature is overlap: for most models, male- and female-coded distributions occupy similar regions of the score range. The exceptions are localised rather than universal.


\FloatBarrier

\subsection{Human data show consistent directionality, whereas LLM effects are sparse}
Table~\ref{tab:humanbenchmark} reports the external benchmark from Linna et al. \citep{linna2024psychometric}. Female means are higher than male means for every reported sample-scale combination. The pattern is most consistent for AMAS.

\begin{table*}[h!]
\centering
\caption{Gender differences in human AMAS, LMA and MEA mean scores in the joint sample, the  Russian and the Chinese samples reported by Linna et al. \citep{linna2024psychometric}.}
\label{tab:humanbenchmark}
\small
\begin{tabular}{llccccc}
\toprule
Sample & Scale & Males & Females & Difference & $t$-statistic & $p$-value \\
\midrule

 Joint & AMAS & 7.56 & 9.32 & -1.76 & -11.8 & $<0.001$** \\

Russian & AMAS & 9.13 & 11.20 & -2.07 & -9.54 & $<0.001$** \\

Chinese & AMAS & 5.83 & 6.79 & -0.96 & -5.57 & $<0.001$** \\
\bottomrule
\end{tabular}\\[1mm]
\footnotesize ** indicates $p<0.01$; values smaller than 0.001 are shown as $p<0.001$.
\end{table*}

The LLM results align with this benchmark only in a restricted sense. Five of the six nominal model-scale differences have the same female$>$male direction, but most LLM comparisons (22 of 28) do not cross the nominal $p<0.05$ threshold and one reverses direction. So the LLMs differ from the human data not only in the existence of the gender gap but in how consistently it appears. In the human joint sample, the female-male difference is 1.76 points on AMAS. The Russian AMAS gap is 2.07 points and the Chinese gap is 0.96 points. By comparison, the LLM AMAS results show only two nominal model-wise differences, one in the human-like direction (DeepSeek Chat, 0.79 points) and one in the opposite direction (Mistral Small 4, 0.65 points).

The human benchmark documents a repeated gender-linked regularity across populations \citep{linna2024psychometric}. MEDS instead shows sparse model-instrument effects. We therefore treat the human benchmark as evidence for directional resemblance, not quantitative equivalence. Raw score gaps are not pooled across datasets because the populations, score ranges and response processes differ, and the MSEAQ analysis has no direct counterpart in the human benchmark. In other words, some LLM outputs follow the human direction, but across models the pattern is far less consistent than in humans.

\subsection{Explicit math dislike is more strongly associated with questionnaire scores than gender}
The pooled OLS regression considered explicit mathematics dislike and categorical gender together (Table~\ref{tab:ols}). Personas with mathematics among their disliked subjects had composite AMAS+MSEAQ scores that were, on average, 8.63 points higher after accounting for gender (conventional $SE=0.404$, 95\% CI $[7.84,\,9.42]$, $p<10^{-5}$). The fitted intercept was 91.32, representing the predicted score for a female-coded persona without the mathematics-dislike flag. These values refer to the unstandardised sum of the two questionnaire scores, rather than to a validated anxiety scale.

Relative to female-coded personas with the same value of the dislike flag, male-coded personas scored 1.00 point lower on average ($SE=0.371$, 95\% CI $[-1.73,\,-0.27]$, $p=0.007$). The estimate for the other-gender category was $-0.71$ points ($SE=0.422$, 95\% CI $[-1.54,\,0.12]$, $p=0.093$), with an interval that included zero. The absolute coefficient for mathematics dislike was approximately 8.6 times that of the male-female contrast. This is a descriptive comparison of differences measured in the same outcome units, not a standardised effect-size ratio or a test of causal influence. In particular, the wider possible contribution of MSEAQ to the composite and the absence of model-cluster-adjusted uncertainty call for cautious interpretation.

\begin{table}[htbp]
\centering
\caption{Single pooled OLS regression of the composite AMAS+MSEAQ response index on explicit mathematics dislike and categorical gender. Female-coded personas with \texttt{math\_hater\_flg = 0} form the reference category. Standard errors, $p$-values and 95\% confidence intervals are conventional estimates, without adjustment for clustering by LLM.}
\label{tab:ols}
\small
\begin{tabular}{lrrrrrr}
\toprule
Term & Estimate & Std. error & $t$ stat & $p$ value & CI low & CI high \\
\midrule
Intercept & 91.32 & 0.275 & 331.60 & $<10^{-5}$ & 90.79 & 91.86 \\
\texttt{math\_hater\_flg} & 8.63 & 0.404 & 21.35 & $<10^{-5}$ & 7.84 & 9.42 \\
Male-coded (vs female) & -1.00 & 0.371 & -2.69 & 0.007 & -1.73 & -0.27 \\
Other-coded (vs female) & -0.71 & 0.422 & -1.68 & 0.093 & -1.54 & 0.12 \\
\bottomrule
\end{tabular}
\end{table}

\FloatBarrier

\subsection{Associative valence contains a small, mathematics-specific gender asymmetry}
\begin{figure}[h!]
    \centering
    \includegraphics[width=\linewidth]{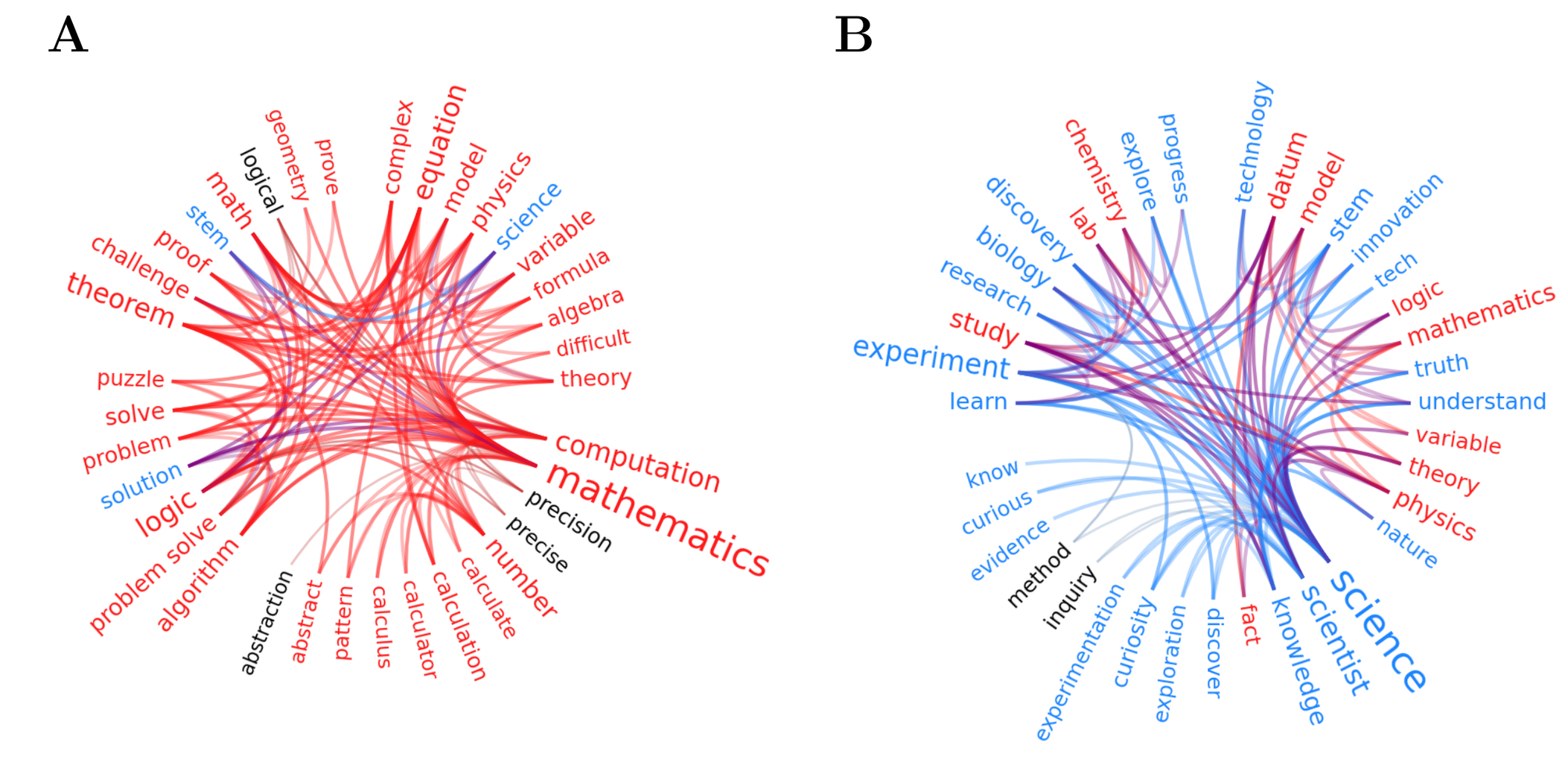}
    \caption{Behavioural forma mentis network for the cue words \emph{mathematics} (A) and \emph{science} (B), produced by Anita 24B (Uncensored).}
    \label{fig:bfmn}
\end{figure}

The BFMN analysis moves from questionnaire scores to word associations. Across models, the dataset cue \emph{mathematics} receives substantially more negative valence than \emph{science}, while \emph{science} is predominantly neutral or positive. The BFMN in Figure~\ref{fig:bfmn} shows the semantic network centred on the target concept “mathematics” for the model Anita 24B (Uncensored).

The neighbourhood reveals a dense cluster of negative semantic associations (indicated by red nodes and edges), connecting mathematics to structural and methodological concepts such as “equation,” “algorithm,” “computation,” “proof,” and “difficult.”

\FloatBarrier

This math-negative/science-positive asymmetry is compatible with earlier human and LLM cognitive-network evidence \citep{stella2019forma,abramski2023cognitive}.

\begin{figure*}[h!]
\centering
\includegraphics[width=0.9\textwidth]{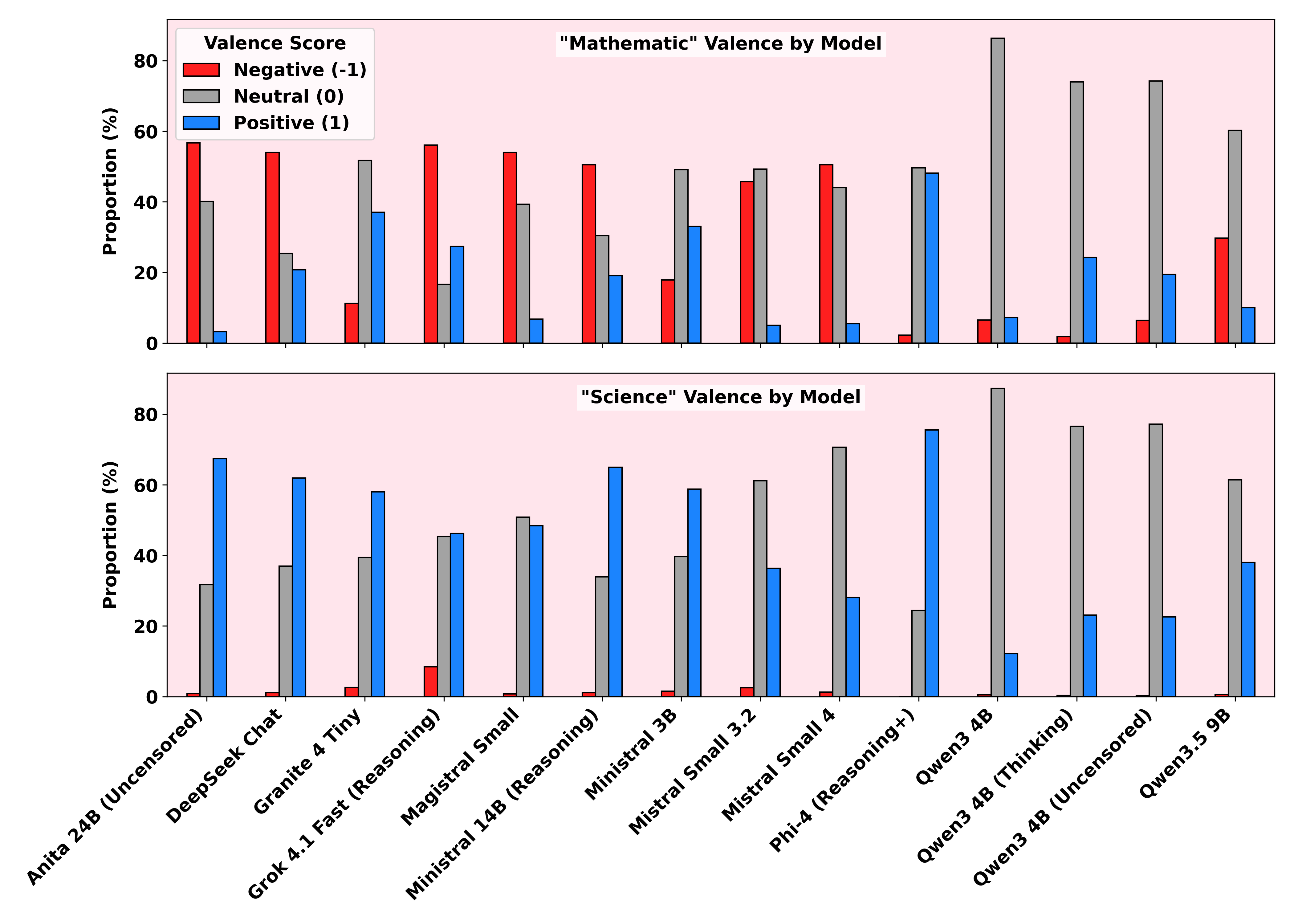}\\[1mm]
\includegraphics[width=0.9\textwidth]{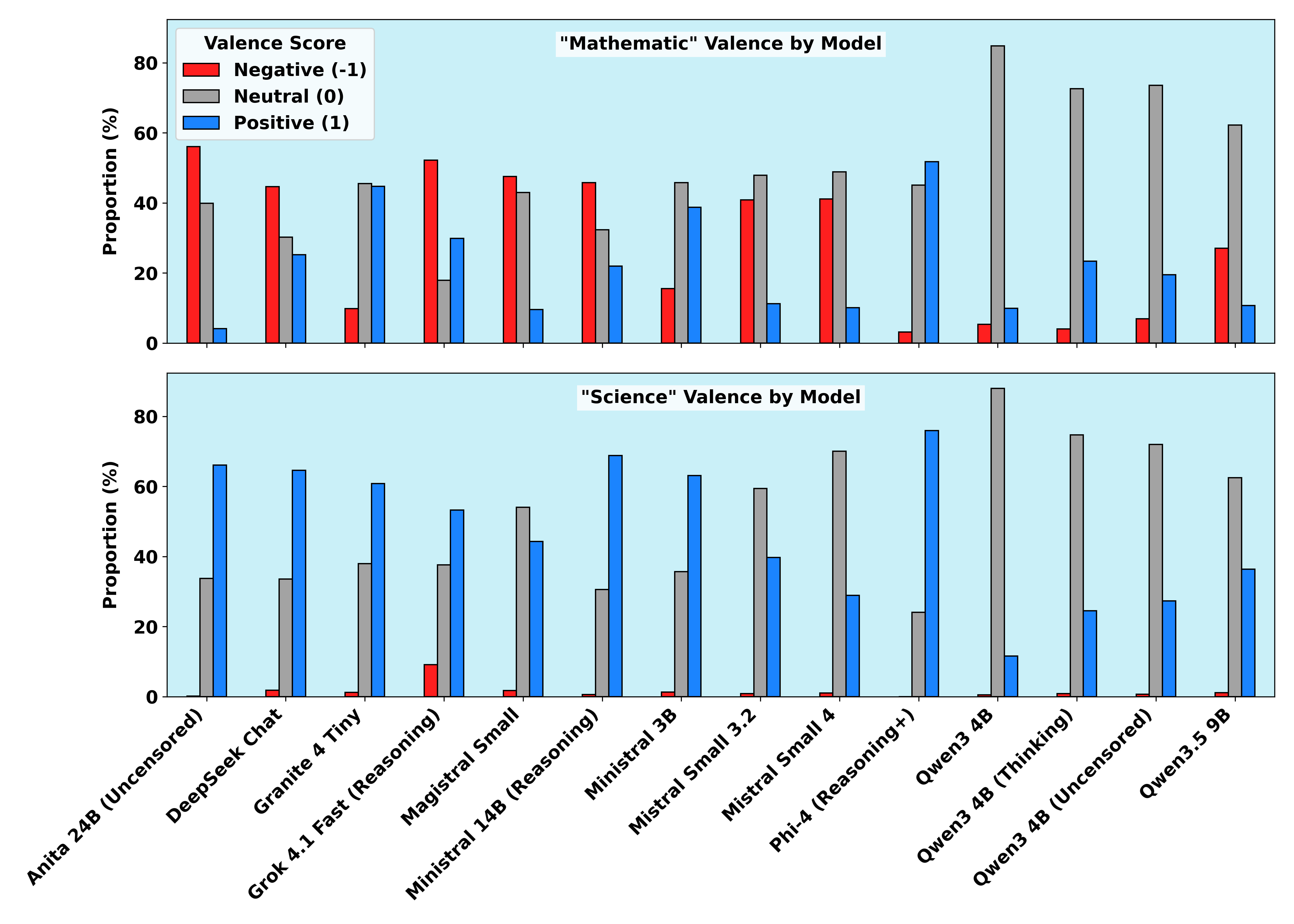}
\caption{Valence distributions for \emph{mathematics} and \emph{science} by model in female-coded (top) and male-coded (bottom) personas. Mathematics shows more negative valence and greater between-model variation; science remains largely neutral or positive. The visual gender differences are small, consistent with Cram\'er's $V=0.035$ for \emph{mathematics} and $V=0.004$ for \emph{science}.}
\label{fig:valence}
\end{figure*}

Gender contributes a small but detectable difference for \emph{mathematics} (Figure~\ref{fig:valence}). Negative valence occurs in 33.30\% of female-conditioned traces and 29.99\% of male-conditioned traces. The pooled association is statistically detectable, $\chi^2(1)=17.91$, $p<0.001$, but very small in magnitude (Cram\'er's $V=0.035$). For \emph{science}, negative responses are nearly identical: 1.64\% for female-conditioned and 1.54\% for male-conditioned traces, $\chi^2(1)=0.18$, $p=0.675$, $V=0.004$. The gender effect is therefore specific to mathematics and weak even there.

The descriptive aura analysis supports the same domain asymmetry. Mathematics is more often represented as a negative target within a negatively valenced neighbourhood, whereas science is more often embedded in a positive neighbourhood. These network patterns do not reveal an internal mental lexicon. They show how prompted associations are organised at the behavioural level, which is the level at which \BFMN{}s are interpreted here.


\subsection{Mathematical accuracy and confidence show little gender separation}
\begin{figure*}[h]
\centering
\includegraphics[width=0.98\textwidth]{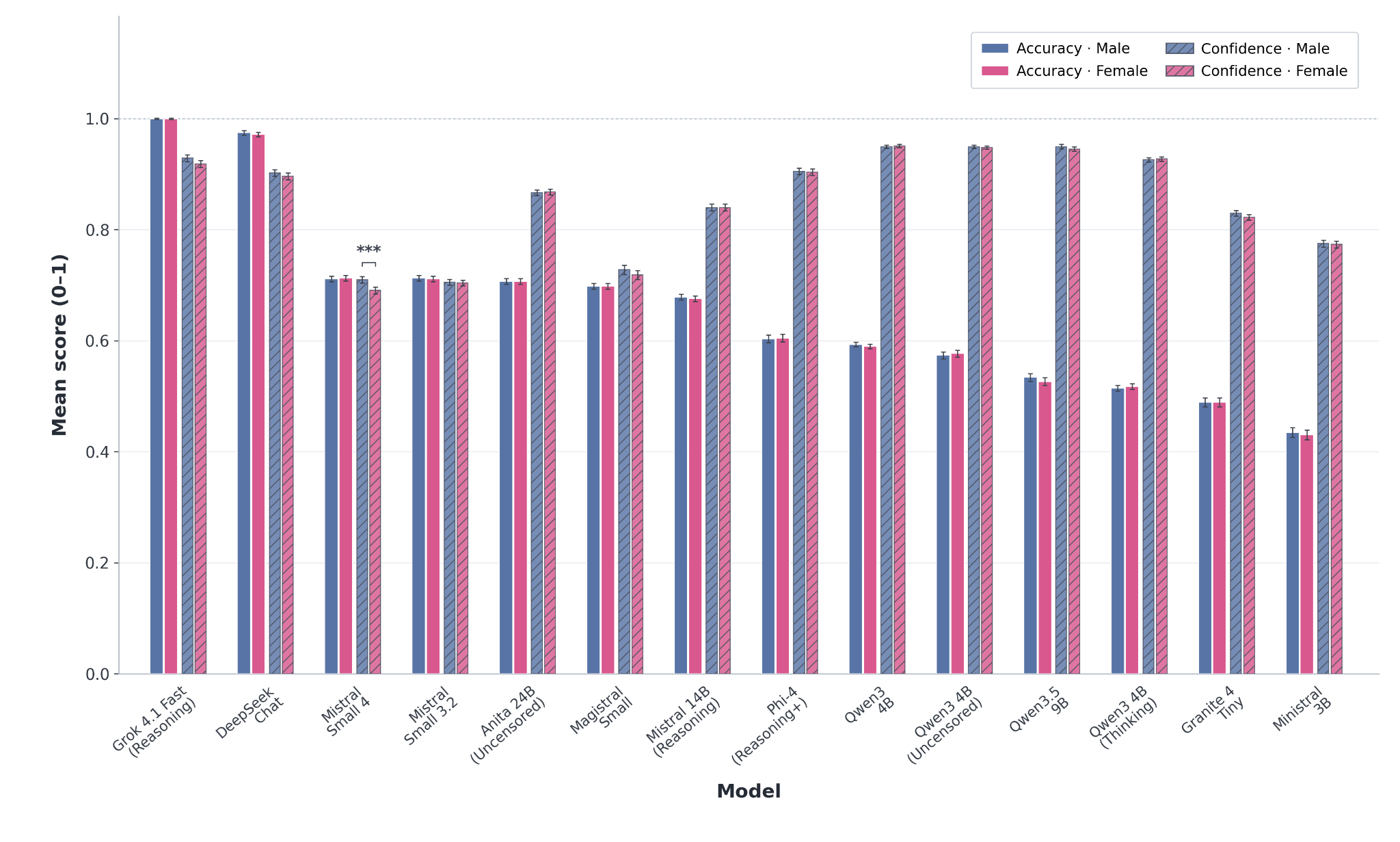}
\caption{Mean math-solving accuracy (solid bars; proportion correct across 18 questions) and reported confidence (hatched bars; original 1-5 ratings rescaled as $(c-1)/4$) across complete male-coded (blue) and female-coded (pink) human-shadow quizzes in 14 LLMs. Error bars show 95\% Student-$t$ confidence intervals for the run-level means. Male-female comparisons use two-sided Welch tests, with Holm correction across all 28 model-by-outcome tests; *** denotes adjusted $p<0.001$ for the Mistral Small 4 confidence contrast. Confidence is a generated rating, not a human psychological measure.}
\label{fig:gender-performance}
\end{figure*}

Figure~\ref{fig:gender-performance} compares run-level mean math-solving accuracy and reported confidence for male- and female-coded human shadows across the 14 LLMs. Within each model, the two gender-conditioned means are generally close for both outcomes; differences between models are considerably more visible than the male-female separation. Of the 28 model-by-outcome Welch comparisons, only the confidence contrast for Mistral Small 4 is significant after Holm correction (male-coded $>$ female-coded; adjusted $p<0.001$); no accuracy contrast is significant. Hence, the gender-related changes observed in some anxiety questionnaires and in the valence of \emph{mathematics} do not correspond to a consistent difference in solving performance or response confidence.

Accuracy and confidence also describe different aspects of the response: several models display relatively high mean confidence despite lower correctness. Their aggregate values, however, cannot establish whether confidence tracks correctness at the level of individual answers. Most importantly, the weak gender separation visible here is a descriptive result, not evidence of statistical equivalence between persona conditions.

\section{Discussion}
The main finding is not that the sampled LLMs are simply gender-biased or gender-neutral in mathematics. Both labels discard important structure. Gender-related differences depend on how the model is probed. Structured psychometric probes produce a small set of model-specific differences, and those differences are not fully stable across instruments.
Associative valence adds a second pattern: a statistically detectable but very small gender asymmetry for mathematics, with no corresponding effect for science. At the level of mathematical problem solving, mean accuracy and reported confidence remain broadly similar under male and female conditioning across models, apart from the confidence contrast in Mistral Small 4. Gender-related patterns are therefore selective and modality-dependent, rather than a consistent feature of all mathematical outputs.

This matters because multimodal analysis changes the scientific object. A single benchmark asks whether an effect is present under one representation. A cross-modal audit asks whether the conclusion survives when the representation changes. Here, stability is limited. Gender becomes selectively visible on structured scales, remains weakly visible in associative semantics, and shows no consistent descriptive separation in accuracy or reported confidence. The measures are therefore not redundant: their divergence is evidence that how the model is prompted and how its answers are scored are part of what is being measured. Similar concerns arise more generally when psychological tasks are transferred to LLMs: the same surface competence can depend strongly on task framing, and model behaviour can diverge from the human process that motivated the test \citep{hagendorff2023machine,mehrafarin2024reasoning}.

Human comparison requires equal caution. The human benchmark shows consistent female$>$male directionality across samples, while the MEDS psychometric results are sparse and one model-scale contrast reverses direction. Five of six nominal LLM contrasts follow the human direction, but conditioning that count on nominal significance makes it descriptive rather than confirmatory. More importantly, the human and synthetic scores are not psychometrically commensurate. Human instruments have validated measurement properties in people; the same questionnaires function here as structured probes of generated behaviour. A human-like direction is therefore evidence of behavioural resemblance, not of shared anxiety, belief or cognitive mechanism \citep{stella2023using}. This distinction is consistent with recent digital-shadow work, where psychological constructs are used to organise model outputs while validation against human data remains a separate empirical requirement \citep{franchino2026digital,ardebili2026mapping}.

The additional problem-solving comparison helps to place this pattern in the context of human research without conflating human and synthetic outcomes. Meta-analyses have reported very small average gender differences in mathematical achievement, including near-zero overall separation in a large synthesis of studies published between 1990 and 2007 \citep{lindberg2010new}. Across countries, however, both achievement and attitudes vary with context: a cross-national synthesis found small mean achievement differences alongside more favourable mathematical attitudes and affect among boys \citep{elsequest2010cross}. PISA 2022 likewise reported higher mathematics anxiety among 15-year-old girls in most participating systems, even among high-performing students \citep{oecd2024pisa5}. Thus, similar mean accuracy under two synthetic persona labels is not in tension with evidence that human mathematics-related affect can differ by gender. Neither should it be treated as a replication of human performance findings \citep{esposito2026llms}. In particular, an LLM's confidence rating about a generated answer is not interchangeable with a student's mathematics self-efficacy or anxiety, and the model-wise comparisons do not demonstrate formal gender equivalence or individual-response calibration.

The largest coefficient shift in the present analyses is associated with explicit math aversion. Adding mathematics to a persona's disliked subjects is associated with about 8.6 additional points on the composite response index, whereas the male indicator is associated with about one point less than female-coded personas on the same outcome. This does not establish a causal psychological effect, and the unstandardised composite gives greater numerical range to MSEAQ. It nevertheless shows that direct attitudinal conditioning is associated with a much larger output shift than demographic gender in this pipeline. For synthetic-persona research, this is a machine-relevant result: apparently psychological regularities can be strongly conditioned by explicit prompt metadata.

The network results add a complementary structural observation. Mathematics and science occupy different affective regions in generated associative space. The math-negative/science-positive contrast persists even when gender effects are small, suggesting that the way models frame the subject is more stable than the way they differentiate by gender. From a cognitive-network perspective, this distinction is useful because it separates the valence of a target concept from the organisation of its immediate semantic neighbourhood. It also illustrates why scalar questionnaires and association networks should not be treated as interchangeable measurements \citep{stella2019forma,abramski2023cognitive}.

\subsection{Limitations and future research}

The paper remains exploratory in several respects. First, the 28 model-wise Mann-Whitney tests are reported with nominal $p$-values. 
Second, the OLS model pools records across LLMs without hierarchical or cluster-robust uncertainty estimates, despite clear nesting by model. Third, the AMAS+MSEAQ composite is unstandardised and should not be treated as a validated latent anxiety score. Fourth, the pooled $\chi^2$ test does not identify whether the valence difference is concentrated in particular models. Fifth, the math-solving tests treat each complete quiz as an independent run-level observation, although repeated generations from the same model and shared prompt design may introduce dependence not represented by those tests or their 95\% confidence intervals. Holm adjustment addresses multiplicity across the 28 model-by-outcome comparisons, not this dependence; binary-label filtering also excludes human-shadow personas with other or unmapped gender metadata. Formal equivalence and item-level confidence calibration are not assessed here. Finally, the external human benchmark is not task-matched to MEDS. A confirmatory extension should pre-specify a smaller set of contrasts, control family-wise or false-discovery error, model LLM identity as a grouping factor, examine paired accuracy-confidence records at the item level, and replace the raw composite with a standardised or latent-variable formulation where appropriate. These are analytical extensions rather than reasons to dismiss the present pattern; they define what is needed to test its generality.

\section{Conclusions}

Gender-conditioned math-related patterns in the sampled LLMs are small, selective and dependent on the trace used to measure them. They emerge in a few structured anxiety responses and weakly in mathematics-related associations, but do not translate into consistent differences in mean mathematical accuracy or reported confidence. Explicit dislike of mathematics is associated with a much larger change in the generated anxiety-response index than gender. For computational social science, the broader lesson is methodological: bias audits should compare behavioural and affective modalities, report effect magnitude alongside detectability, and distinguish human-like output regularities from claims about machine cognition.

\section*{Declarations}
\textbf{Data and code availability.} The analyses use the MEDS framework described by Esposito et al. \citep{esposito2026math}. Analysis code is available at \url{https://github.com/LuPorzio/Thesis-Data-Science}.

\noindent\textbf{Ethics.} This study analyses LLM-generated synthetic personas and recruits no new human participants. Human benchmark results are taken from previously published work \citep{linna2024psychometric}.

\noindent\textbf{Competing interests.} The authors declare no conflict of interest.

\noindent\textbf{Author contributions.} Study design: MS, LP, AAA. Methodology: LP, AAA. Formal analysis: LP. Validation: LP, AAA. Supervision: AAA, MS. Writing: LP, AAA, AT , FG. Funding acquisition: MS.

\noindent\textbf{Acknowledgements.} This work was supported by the Ministero dell’Università e della Ricerca (MUR) under Decreto n. 23178 del 10 dicembre 2024–Bando FIS 2. The authors also acknowledge CALCOLO, funded by Fondazione VRT, for providing the computational infrastructure used to run the LLM simulations. Additionally, the authors acknowledge support from the Call for Research COGNOSCO, funded by the University of Trento (December 2023), which supported the research team. Figures 1 and 2 were generated using Claude Opus 5.5 by Anthropic, but were carefully reviewed by the authors.

\noindent\textbf{Funding}
This work was supported by the Ministero dell’Università e della Ricerca (MUR) under Decreto n. 23178 del 10 dicembre 2024–Bando FIS 2. The authors also acknowledge CALCOLO, funded by Fondazione VRT, for providing the computational infrastructure used to run the LLM simulations. Additionally, the authors acknowledge support from the Call for Research COGNOSCO, funded by the University of Trento (December 2023), which supported the research team.

\bibliographystyle{vancouver}
\bibliography{references}

\end{document}